\documentclass[11pt]{article}

\usepackage{jcappub} 
\usepackage[normalem]{ulem}
\usepackage[T1]{fontenc}
\usepackage{slashed,amsmath,amsfonts,amssymb,bbm}
\usepackage{mathrsfs,wasysym}
\usepackage{units}
\usepackage{graphicx}
\usepackage{makecell}
\usepackage{booktabs,multirow}
\usepackage{commath}
\usepackage{xspace}
\usepackage[dvipsnames]{xcolor} 
\usepackage{comment}
\definecolor{darkblue}{rgb}{0,0,0.5}
\definecolor{darkgreen}{rgb}{0.0,0.5,0.2}
\definecolor{darkred}{rgb}{0.6,0,0}
\usepackage{hyperref}
\usepackage[capitalise]{cleveref}
\usepackage{orcidlink}

\subheader{\rm IFT-UAM/CSIC-26-199}

\title
{
Annual modulation to discriminate velocity-dependent interactions in  sub-GeV dark matter direct detection
}

\author[a,b]{D.~Alonso-González\,\orcidlink{0000-0002-7572-9184},}
\author[a]{D.~Cerde\~no\,\orcidlink{0000-0002-7649-1956}}
\affiliation[a]{Instituto de F\'isica Te\'orica IFT-UAM/CSIC, 
Cantoblanco, E-28049, Madrid, Spain}
\affiliation[b]{Departamento de F\'isica Te\'orica, Universidad Aut\'onoma de Madrid, Cantoblanco,\\ E-28049, Madrid, Spain}
\emailAdd{david.alonsogonzalez@uam.es}
\emailAdd{davidg.cerdeno@ift.csic.es}

\abstract
{
The annual modulation of the event rate is one of the most distinctive signatures of particle dark matter (DM) in direct detection. Since the time-dependent component is only a small fraction of the total rate, for heavy WIMP searches the signal is limited by the gradual increase in exposure of future detectors. In contrast, for sub-GeV DM the gain in sensitivity comes from a reduction of the experimental threshold and large interaction cross sections are still allowed. Future low-threshold experiments might be able to observe tens of thousands of events. We show that, in this regime, the time dependence of the signal can be used to gain information about the DM interaction, and to identify operators of the non-relativistic effective field theory that explicitly depend on the DM velocity. We illustrate this with the operator $\mathcal{O}_8$, which can dominate when the DM couples axially to a vector mediator. Although this operator can mimic the recoil spectrum of the standard spin-independent interaction, $\mathcal{O}_1$, the two interactions predict very different annual modulation signatures. Using SuperCDMS SNOLAB and its proposed zero-voltage upgrades, we show that the time information reduces the number of signal events needed to distinguish them by about an order of magnitude, and we determine the regions of the parameter space where such a discrimination is possible.
}

\begin{document}

\notoc

\maketitle

\section{Introduction}
\label{sec:intro}

A wide range of astrophysical and cosmological observations point to the existence of dark matter (DM), a non-luminous component that dominates the matter content of the Universe, but whose particle nature remains unknown~\cite{Bertone:2004pz,Bertone:2016nfn,Cirelli:2024ssz,Planck:2018vyg}. If DM is made of new particles beyond the Standard Model (SM), it could be observed in direct detection experiments through its scattering off nuclei in underground detectors~\cite{Goodman:1984dc}. For decades these experiments have focused on Weakly Interacting Massive Particles (WIMPs) with masses above a few GeV~\cite{Jungman:1995df,Arcadi:2017kky,Arcadi:2024ukq} and, in the absence of a signal, have placed increasingly stringent constraints on their interactions~\cite{Schumann:2019eaa,Billard:2021uyg,Akerib:2022ort}.

These results, together with the development of theoretical models of lighter thermal DM~\cite{Boehm:2003hm,Pospelov:2007mp,Battaglieri:2017aum,Knapen:2017xzo,Lin:2019uvt,Essig:2022dfa}, have motivated searches for sub-GeV DM. Some experiments look for DM--electron scattering~\cite{Essig:2011nj,SENSEI:2020dpa,DAMIC-M:2023gxo}, while others push the threshold for nuclear recoils down to the eV scale, which is the focus of this work. Cryogenic, gaseous and liquid-noble experiments have already set limits on sub-GeV DM with low-threshold nuclear-recoil searches~\cite{SuperCDMS:2014cds,SuperCDMS:2015eex,SuperCDMS:2015lcz,SuperCDMS:2017mbc,SuperCDMS:2017nns,SuperCDMS:2018gro,CRESST-II:2014ezs,CRESST:2015txj,CRESST:2018vwt,CRESST:2019jnq,CRESST:2022lqw,EDELWEISS:2012xot,EDELWEISS:2016boq,EDELWEISS:2016nzl,NEWS-G:2017pxg,NEWS-G:2024jms,XENON:2026qow,LZ:2025igz,PandaX:2025rrz}, and SuperCDMS SNOLAB~\cite{SuperCDMS:2016wui,SuperCDMS:2022kse}, with cryogenic germanium and silicon detectors and proposed upgrades with eV and sub-eV thresholds, will extend this reach significantly.

A characteristic signature of DM in these experiments is the annual modulation of the event rate~\cite{Drukier:1986tm,Freese:1987wu,Freese:2012xd}, caused by the motion of the Earth around the Sun, which changes the relative velocity between the detector and the DM halo over the year. This signature helps to distinguish a DM signal from backgrounds, but it is typically only a small fraction of the total expected rate~\cite{Freese:2012xd}. The DAMA/LIBRA experiment has reported a long-standing modulation signal~\cite{DAMA:2008jlt,Bernabei:2013xsa,Bernabei:2018jrt,Bernabei:2021kdo}, but experiments using the same target, COSINE-100 and ANAIS-112, have found results incompatible with it~\cite{COSINE-100:2024nfa,Amare:2025dfq,ANAIS-112:2025fne}. Moreover, despite extensive attempts to interpret the DAMA/LIBRA modulation within the non-relativistic effective field theory (NREFT) framework, including velocity-dependent, inelastic and anapole interactions~\cite{Scopel:2015baa,Kang:2018qvz,Kang:2018oej,Kang:2019uuj}, a recent analysis concludes that agreement between the different experiments is not possible, even for general NREFT interactions~\cite{Heikinheimo:2026eod}.

For heavy WIMPs, sensitivity improves mainly through a gradual increase in exposure, so a signal just beyond current limits would contain few events and the modulated component would be hard to measure. Nevertheless, for sub-GeV DM this situation can change. The sensitivity improvement in this mass range comes primarily from the reduction of the experimental threshold, and future experiments might be able to access new regions of the parameter space with a sizeable interaction cross section. A signal in one of them could therefore contain a large number of events, enough to measure not only the recoil spectrum but also its time dependence. In fact, annual modulation searches have already been used to constrain sub-GeV DM~\cite{XMASS:2018xyo}. In this work, we expand on some of the ideas introduced in Ref.~\cite{Gerstmayr:2015} to study how the modulation can allow us to characterise the DM interaction once a signal has been observed.

The interaction between DM and nuclei can be described in terms of the NREFT~\cite{Fitzpatrick:2012ix,Anand:2013yka}, which contains, besides the standard spin-independent (SI) and spin-dependent (SD) interactions, operators that depend on the momentum transfer and on the DM velocity. Which operator dominates is fixed by the underlying particle physics model~\cite{Dent:2015zpa,DelNobile:2018dfg}, so identifying it in a signal would be a valuable piece of information on the nature of DM. Several works have studied how well this can be done with the recoil spectra measured with one or several targets~\cite{Peter:2013aha,Catena:2014epa,Gluscevic:2015sqa,Brenner:2022qku}. For light DM this task is harder. When the DM is much lighter than the target nucleus, a change in the DM mass amounts to a rescaling of the velocities probed at each recoil energy, so a different weighting of the velocity distribution can be largely compensated by a different mass. As a result, operators with a different velocity dependence can produce almost the same spectrum for slightly different DM masses. This compensation, however, does not extend to the time dependence of the rate, which reflects how each operator weights the velocity distribution~\cite{DelNobile:2015tza,DelNobile:2015rmp}. The use of the annual modulation to break this degeneracy was studied in Ref.~\cite{Witte:2016ydc} for the SI and anapole interactions of WIMPs, and in Ref.~\cite{Catena:2021yre} for a low-threshold detector and DM masses of order 10~GeV. Both works found that the time information only helps for signals larger than those expected in the next generation of experiments. 

In this work we show that this conclusion changes for sub-GeV DM. We study the case of the SI operator, $\mathcal{O}_1$, and the velocity-dependent operator $\mathcal{O}_8$, which appears at tree level when the DM couples axially to a vector mediator, as is necessarily the case for Majorana DM. An $\mathcal{O}_8$ signal reproduces the $\mathcal{O}_1$ recoil spectrum almost exactly for a slightly larger DM mass, but predicts a different annual modulation. We quantify how much this time information helps to distinguish the two operators in SuperCDMS SNOLAB and its proposed upgrades with detectors operated at zero voltage, and how many signal events, with and without it. We find that about $10^5$ signal events are needed, a number consistent with the results of Refs.~\cite{Witte:2016ydc,Catena:2021yre}, and allowed by current limits on sub-GeV DM. We also show that the time information reduces the number of events needed by more than an order of magnitude, and the proposed upgrades could distinguish the two operators over a wide sub-GeV region that is still allowed by current limits.

This article is organised as follows. In \cref{sec:modulation} we review the annual modulation of the rate and the halo integrals that determine it. In \cref{sec:v_dependent_interactions} we discuss how velocity-dependent interactions modify the time dependence of the signal and present a benchmark in which $\mathcal{O}_8$ mimics the $\mathcal{O}_1$ spectrum. In \cref{sec:models} we discuss the models in which each of the two operators dominates. In \cref{sec:results} we describe the experimental setup and the statistical analysis, and present our results. Finally, we conclude in \cref{sec:conclusions}. The background model of the zero-voltage (0V) detectors is described in Appendix~\ref{app:background}.

\section{Annual modulation in direct detection experiments} \label{sec:modulation}

In a direct detection experiment, the expected number of events from the elastic scattering of a DM particle, $\chi$, with mass $m_\chi$ off a target nucleus with mass $m_T$ in a given energy bin $k$ with energies $[E_k,E_{k+1}]$, is given by
\begin{equation} \label{eq:Nk}
    N_k=\epsilon\int_{E_k}^{E_{k+1}}dE_R\ \varepsilon(E_R)\int dE_R'\ \mathcal{G}(E_R',E_R)\ \frac{dR}{dE'_R}\, ,
\end{equation}
where $\epsilon$ is the exposure, $\varepsilon(E_R)$ is the energy-dependent efficiency and $\mathcal{G}(E_R',E_R)$ is the energy resolution of the experiment. The differential rate, $dR/dE_R$, which depends on the target nucleus, is given by
\begin{equation} \label{eq:diffrate}
    \frac{dR}{dE_R}=\frac{\rho_\chi}{m_\chi m_T}\int_{v>v_\text{min}}d^3v\ v\ f(\mathbf{v},t)\ \frac{d\sigma_{\chi T}}{dE_R}\ ,
\end{equation}
where $\rho_\chi$ is the local DM density and we are integrating over all the possible incident DM velocities, $v=|\mathbf{v}|$, described by the velocity distribution function in the laboratory frame, $f(\mathbf{v},t)$, which changes throughout the year due to the time-varying motion of an observer on Earth. The integral lower limit $v_\text{min}$ refers to the minimum velocity required to induce a recoil of energy $E_R$ and is calculated from basic kinematics as $v_\text{min}=\sqrt{m_TE_R/(2\mu_T^2)}$ with $\mu_T$ the DM--nucleus reduced mass.

In the context of the NREFT, the differential DM-target cross section, $d\sigma_{\chi T}/dE_R$, is parametrized in terms of nuclear form factors $\mathcal{F}_{i,j}^{N,N'}(v^2,q^2)$. Within the standard NREFT basis~\cite{Fitzpatrick:2012ix}, constructed at leading order in the non-relativistic expansion, the operators are at most linear in the transverse velocity $\vec v^\perp$, so that the form factors are at most linear in $v^2$ and the velocity dependence can be factored out of the nuclear response functions. As a result, the rate can always be written as a sum of two terms, each proportional to a specific ``halo integral'', which encodes the astrophysical information. The first one is the mean inverse velocity,
\begin{equation} \label{eq:eta}
    \eta(v_{\rm{min}},t)=\int_{v>v_\text{min}}d^3v\ \frac{f(\mathbf{v},t)}{v} \ ,
\end{equation}
which multiplies the velocity-independent part of the form factors. The second one~\cite{DelNobile:2015tza,Catena:2021yre},
\begin{equation} \label{eq:etatilde}
    \tilde\eta(v_{\rm{min}},t)=\int_{v>v_\text{min}}d^3v\ v\ f(\mathbf{v},t) \ ,
\end{equation}
multiplies the terms proportional to $v^2$, which only appear for operators that depend explicitly on the DM velocity. Thus, for operators that do not depend on the velocity (such as the standard SI or SD interactions) the rate is simply proportional to $\eta(v_\text{min},t)$, whereas for velocity-dependent operators it is a combination of $\eta(v_\text{min},t)$ and $\tilde\eta(v_\text{min},t)$, as we will see later.\footnote{Operators of higher order in $\vec v^\perp$ would lead to additional halo integrals of the form $\int d^3v\, v^{2n-1} f(\mathbf{v},t)$, but they are subleading and not considered here.} This factorization separates the astrophysical input, encoded in the halo integrals, from the particle and nuclear physics, encoded in the form factors. In particular, the time dependence of the rate enters only through $\eta$ and $\tilde\eta$.

The time dependence of the halo integrals arises entirely from $f(\mathbf{v},t)$. While the velocity distribution is typically assumed to be stationary in the galactic rest frame, the motion of the Earth around the Sun induces a time-dependent boost that maps the galactic frame distribution into the laboratory frame, which affects the apparent velocities with which DM reaches the experiment at any moment.

Assuming that $\tilde f(\mathbf{v})$ is the velocity distribution function in the galactic rest frame, the velocity distribution in the laboratory frame can be obtained through a Galilean boost
\begin{equation}
    f(\mathbf{v},t)=\tilde f(\mathbf{v}_\text{obs}(t)+\mathbf{v}) \ ,
\end{equation}
where
\begin{equation}
    \mathbf{v}_\text{obs}(t)=\mathbf{v}_\odot+\mathbf{V}_\oplus(t)
\end{equation}
is the velocity of the laboratory frame relative to the galactic rest frame, $\mathbf{v}_\odot$ is the velocity of the Sun relative to that frame and $\mathbf{V}_\oplus(t)$ is the velocity of the Earth relative to the Sun, which encodes the annual variation \cite{Freese:2012xd}. For the Standard Halo Model (SHM), which assumes a non-rotating, smooth background halo component, the Sun's velocity can be written as
\begin{equation}
    \mathbf{v}_\odot=\mathbf{v}_\text{{LSR}}+\mathbf{v}_{\odot,\text{pec}} \ ,
\end{equation}
where $\mathbf{v}_\text{LSR}=(0,238,0)$~km/s is the velocity of the Local Standard of Rest and $\mathbf{v}_{\odot,\text{pec}}=(11.1,12.2,7.3)$~km/s is the Sun's peculiar velocity, both expressed in galactic coordinates. Finally, the Earth velocity, which varies throughout the year, can be parametrized as
\begin{equation}
    \mathbf{V}_\oplus(t)=V_\oplus\times\left(\begin{array}{ccc}
        0.9941\cos(\omega\Delta t)-0.0504\sin(\omega\Delta t) \\
        0.1088\cos(\omega\Delta t)+0.4946\sin(\omega\Delta t) \\
        0.0042\cos(\omega\Delta t)-0.8677\sin(\omega\Delta t)
    \end{array}\right) \ ,
\end{equation}
where $V_\oplus=29.8$~km/s is the average orbital speed of the Earth around the Sun, $\omega=\frac{2\pi}{365}$~d${}^{-1}$ and $\Delta t$ is the number of days since March 22nd, 2018 (an arbitrary reference year, which has a negligible effect) \cite{Baxter:2021pqo}. 

In the SHM~\cite{Drukier:1986tm,Freese:1987wu}, the velocity distribution function can be implemented as an isotropic, Maxwellian distribution truncated at some escape velocity,\footnote{Other possibilities include non-truncated or smoothly truncated Maxwellian distributions, anisotropic or triaxial halos, and the anisotropic component associated with the \textit{Gaia} Sausage~\cite{Green:2002ht,Green:2017odb,Evans:2018bqy}. Light DM probes the high-velocity tail of the distribution, where these uncertainties are largest. We study the impact of the escape velocity on our results in \cref{sec:results}.} $v_\text{esc}$, reflecting the fact that DM particles exceeding this velocity are no longer gravitationally bound to the Milky Way and, as a consequence, the population of particles in the extreme high-velocity tail of the distribution is suppressed:
\begin{equation}
    \tilde f(\mathbf{v})=\left\{\begin{array}{ll}
        \frac{1}{N}\left(\frac{1}{\pi v_0^2}\right)^{3/2}e^{-\mathbf{v}^2/v_0^2}, & \text{for }|\mathbf{v}|<v_\text{esc} \\
        0, & \text{otherwise}.
    \end{array}\right.\, ,
\end{equation}
where $N=\text{erf}(z)-2z\exp(-z^2)/\pi^{1/2}$ is the normalization constant and $z=v_\text{esc}/v_0$ \cite{Freese:2012xd}. We adopt the SHM parameters recommended in Ref.~\cite{Baxter:2021pqo}: $v_0=|\mathbf{v}_{\rm LSR}|=238$~km/s, $v_\text{esc}=544$~km/s and $\rho_\chi=0.3$~GeV\,cm$^{-3}$. For this distribution, the mean inverse velocity $\eta(v_\text{min},t)$ can be computed analytically (see Eq.~(11) of Ref.~\cite{Savage:2006qr}), but this is not the case for generalized halo integrals (like $\tilde\eta(v_\text{min},t)$) or for more complex halo model implementations. In general, halo integrals need to be computed numerically.

\begin{figure}[t]
    \centering
    \includegraphics[width=0.8\linewidth]{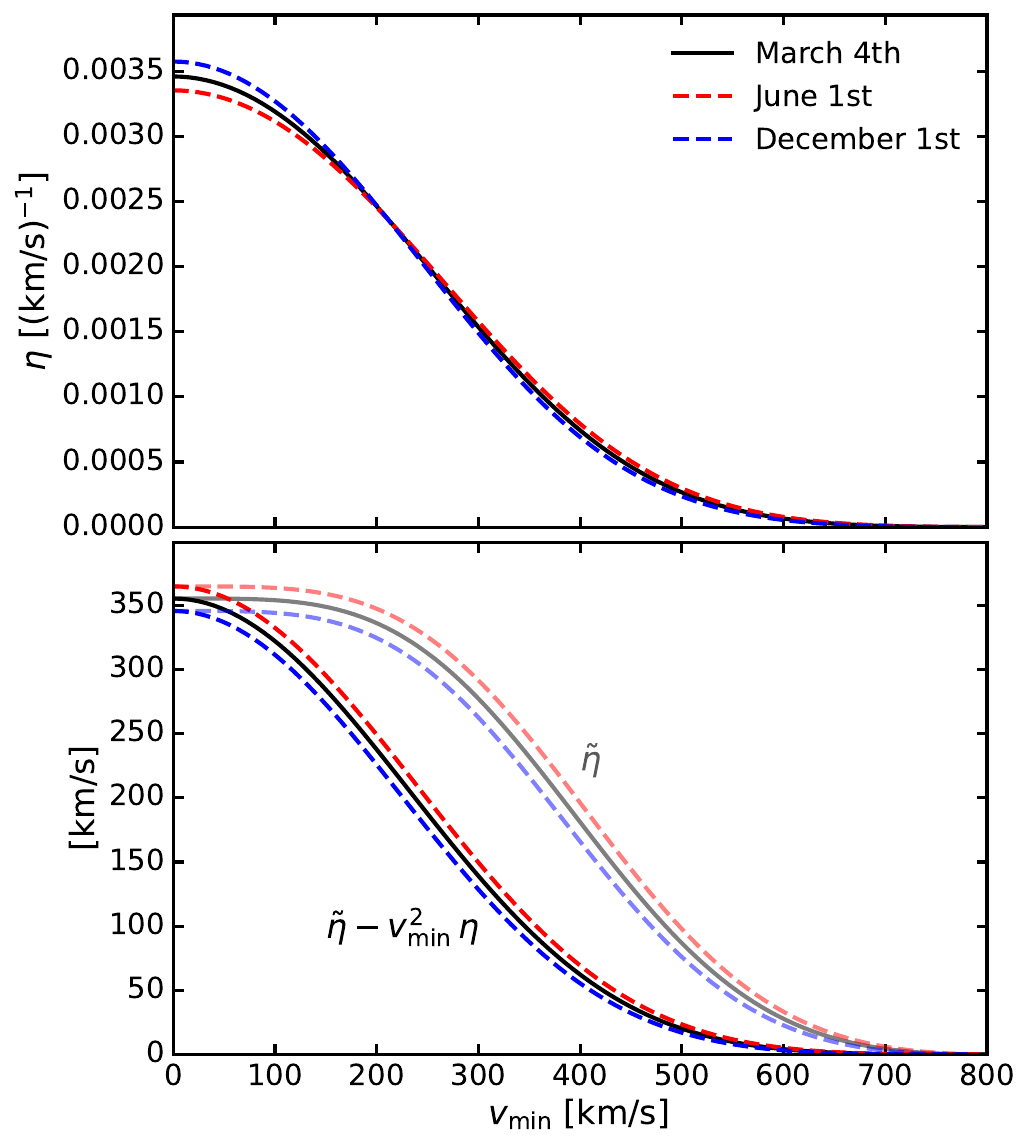}
    \caption{Annual variation of the mean inverse velocity $\eta(v_\text{min})$ (upper panel) and of $\tilde\eta(v_\text{min})$ (lower panel) for the SHM. The lower panel also shows the quantity $\tilde\eta(v_\text{min})-v_{\rm min}^2\eta(v_\text{min})$, that controls the rate of velocity-dependent operators (see \cref{sec:v_dependent_interactions}).}
    \label{fig:etavar}
\end{figure}

In the SHM, the observer velocity reaches its maximum and minimum around June 1st and December 1st, respectively. In \cref{fig:etavar} we show the annual variation of both the mean inverse velocity $\eta(v_\text{min})$ and $\tilde\eta(v_\text{min})$. One can see that $\eta(v_\text{min})$ shows an inversion point, i.e., a value of $v_\text{min}$ (around $200$~km/s for the SHM) at which the curves corresponding to the maximum and minimum values of $v_\text{obs}$ cross, while for $\tilde\eta(v_\text{min})$ this never happens. As we will see in \cref{sec:v_dependent_interactions}, the latter also holds for the combination $\tilde\eta-v_\text{min}^2\eta$, which controls the rate of velocity-dependent operators such as $\mathcal{O}_8$. This translates into a sign change of the annual modulation of rates proportional to $\eta$, such as that of $\mathcal{O}_1$, at the recoil energy corresponding to $v_\text{min}\simeq200$~km/s, which does not occur for the term proportional to $|\vec v^\perp|^2$ that dominates the $\mathcal{O}_8$ rate. Note, however, that the inversion point is only observable if $v_\text{min}$ at the energy threshold lies below $\sim200$~km/s.

To quantify the differences in the time dependence of the signal, it is useful to introduce the annual modulation amplitude \cite{Freese:2012xd},
\begin{equation}
    \Delta(E_R)=\frac12\left(\left.\frac{dR}{dE_R}\right|_\text{Jun. 1st}-\left.\frac{dR}{dE_R}\right|_\text{Dec. 1st}\right)\ ,
\end{equation}
defined as half the difference between the recoil rates evaluated at the times of maximum and minimum detector velocity in the SHM, conventionally taken to be June 1st and December 1st, respectively. $\Delta$ provides a convenient measure of the size of the modulation. Note, however, that close to the kinematic endpoint the time dependence departs from a pure sinusoid. In our statistical analysis (\cref{sec:results}) we therefore do not rely on $\Delta$ but use the full time dependence of the rate.

\section{Velocity-dependent interactions} \label{sec:v_dependent_interactions}

In the NREFT~\cite{Fitzpatrick:2012ix,Anand:2013yka}, DM is assumed to interact with individual nucleons through the most general set of non-relativistic operators consistent with Galilean invariance, Hermiticity, and time-reversal symmetry. These operators, denoted by $\mathcal{O}_i$, are constructed from the DM and nucleon spins, $\vec{S}_\chi$ and $\vec{S}_N$, the momentum transfer, $\vec{q}$, and the transverse relative velocity, $\vec{v}^\perp$. The corresponding effective Lagrangian is written as
\begin{equation}
    \mathcal{L}_{\rm{NREFT}}=\sum_i\sum_{N=p,n}c_i^N\mathcal{O}_i\ ,
\end{equation}
where the coefficients $c_i^N$ parametrize the strength of the DM interaction with protons and neutrons. These coefficients would arise from matching an underlying ultraviolet-complete theory onto the non-relativistic operator basis and encode the low-energy imprint of the DM interactions with SM particles.

To obtain the observable DM–nucleus scattering rate, the single-nucleon interaction must be embedded into the nuclear many-body system. This is achieved by coherently summing the DM–nucleon amplitudes over all nucleons inside the target nucleus and evaluating the resulting nuclear matrix elements between initial and final nuclear states. The nuclear structure dependence of this procedure is encoded in a set of nuclear response functions, which depend, in general, on the momentum transfer and on the DM velocity. As a result, the differential DM--nucleus scattering cross section can be written as 
\begin{equation} \label{eq:crosssection}
    \frac{d\sigma_{\chi T}}{dE_R}=\frac{m_T}{2\pi v^2}\sum_{i,j}\sum_{N,N'=n,p} c_i^Nc_j^{N'}\mathcal{F}_{i,j}^{N,N'}(v^2,q^2)\ ,
\end{equation}
where the form factor functions $\mathcal{F}_{i,j}^{N,N'}$ encode the nuclear responses associated with the operators $\mathcal{O}_i$. Here the coefficients $c_i^N$ have mass dimension $-2$, as obtained when a heavy mediator is integrated out.\footnote{Other conventions are common in the literature, e.g., dimensionless coefficients obtained by multiplying by $4m_\chi m_N$ or by $v_{\rm EW}^2=(246~{\rm GeV})^2$ (the latter is used in \texttt{RAPIDD}~\cite{Cerdeno:2018bty}). They differ by an overall factor common to all operators and do not affect the physical predictions of the theory, provided the coefficients and nuclear response functions are defined consistently.}

The differential cross section from \cref{eq:crosssection} can be directly plugged into \cref{eq:diffrate} to obtain the expected differential rate for any target material. Writing the form factors as $\mathcal{F}_{i,j}^{N,N'}(v^2,q^2)=\mathcal{F}_{i,j}^{(0)N,N'}(q^2)+v^2\,\mathcal{F}_{i,j}^{(2)N,N'}(q^2)$, the rate reads
\begin{equation} \label{eq:rate_eta_etatilde}
    \frac{dR}{dE_R}=\frac{\rho_\chi}{2\pi m_\chi}\sum_{i,j}\sum_{N,N'=n,p} c_i^Nc_j^{N'}\left[\mathcal{F}_{i,j}^{(0)N,N'}(q^2)\,\eta(v_\text{min},t)+\mathcal{F}_{i,j}^{(2)N,N'}(q^2)\,\tilde\eta(v_\text{min},t)\right]\, .
\end{equation}
If the form factors do not depend on the velocity ($\mathcal{F}^{(2)}=0$), the rate is proportional to the mean inverse velocity of \cref{eq:eta}. This is the case, for example, of operators $\mathcal{O}_1=\mathbbm{1}_\chi\mathbbm{1}_N$ and $\mathcal{O}_4=\vec{S}_\chi\cdot\vec{S}_N$, which correspond to the ``traditional’’ SI and SD interactions. For operators that depend explicitly on the transverse velocity, such as $\mathcal{O}_7$ or $\mathcal{O}_8$, both halo integrals contribute. Taking $\mathcal{O}_8=\vec S_\chi\cdot\vec v^\perp$ as an example, its contribution to the rate is
\begin{equation} \label{eq:rate_O8}
    \left.\frac{dR}{dE_R}\right|_{\mathcal{O}_8}=\frac{\rho_\chi}{2\pi m_\chi}\,\frac{C_\chi}{4}\sum_{N,N'=n,p}c_8^Nc_8^{N'}\left[F_M^{N,N'}(q^2)\left(\tilde\eta-v_\text{min}^2\,\eta\right)+\frac{q^2}{m_N^2}F_\Delta^{N,N'}(q^2)\,\eta\right]\, ,
\end{equation}
where $m_N\approx0.939$~GeV is the nucleon mass, $C_\chi=4j_\chi(j_\chi+1)/3$ ($C_\chi=1$ for $j_\chi=1/2$), $F_M$ is the standard SI nuclear response (the same as for $\mathcal{O}_1$) and $F_\Delta$ is a spin-orbit-type response that vanishes for spin-zero nuclei~\cite{Anand:2013yka}. The first term comes from the transverse velocity $|\vec v^\perp|^2=v^2-q^2/(4\mu_T^2)=v^2-v_\text{min}^2$, averaged over the velocity distribution:
\begin{equation} \label{eq:etaperp}
    \tilde\eta(v_\text{min},t)-v_\text{min}^2\,\eta(v_\text{min},t)=\int_{v>v_\text{min}}d^3v\ \frac{v^2-v_\text{min}^2}{v}\,f(\mathbf{v},t)\geq0\, .
\end{equation}
The second term is suppressed by $q^2/m_N^2$ and by the small abundance of isotopes with non-zero spin (e.g., only $^{73}$Ge among the germanium isotopes). For the targets considered here it contributes below the per cent level, so that the $\mathcal{O}_8$ rate is governed by \cref{eq:etaperp}.

\begin{figure}[t]
    \centering
    \includegraphics[width=0.85\linewidth]{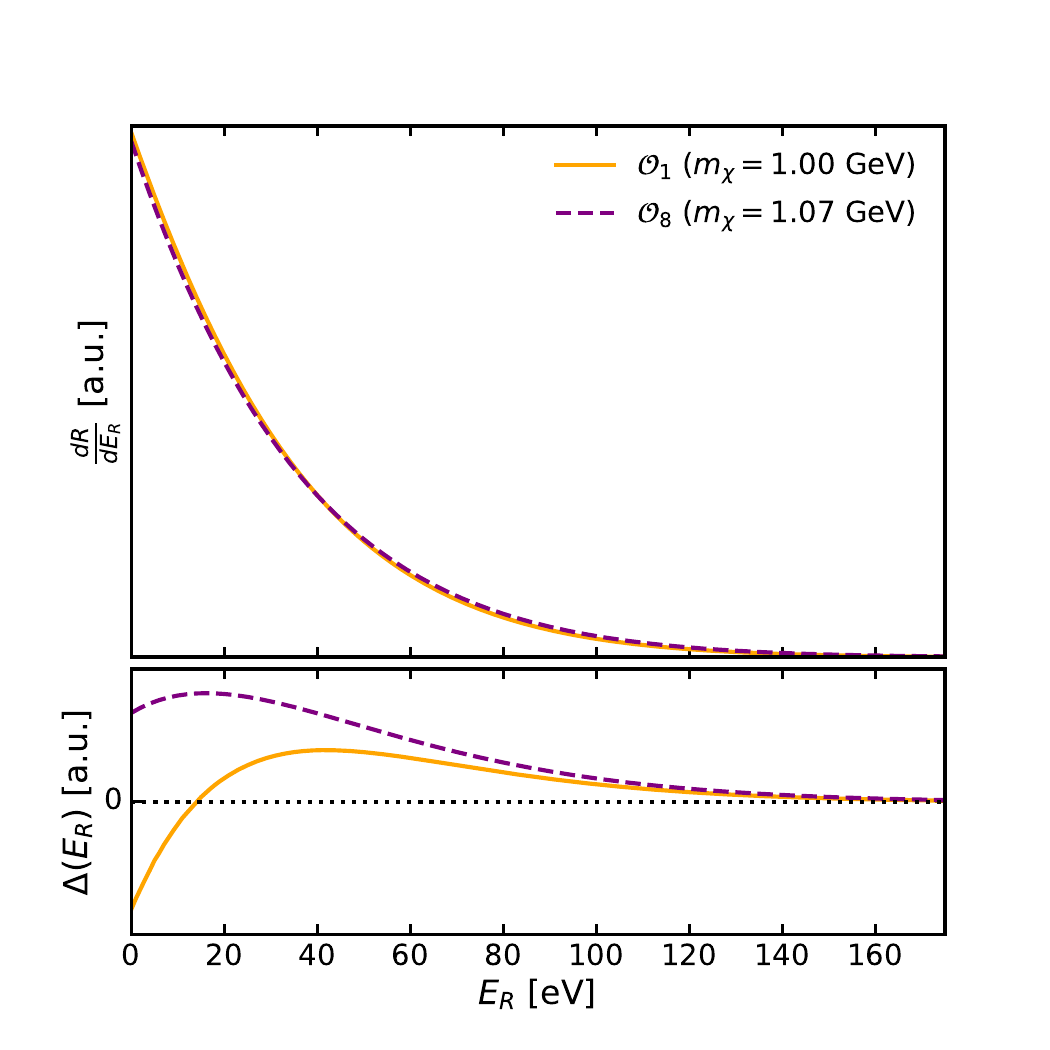}
    \caption{Differential rate (top) and annual modulation amplitude (bottom) in a germanium target for a DM candidate of mass $m_\chi=1.00$~GeV ($m_\chi=1.07$~GeV) coupled to the SM through the NREFT operator $\mathcal{O}_1$ ($\mathcal{O}_8$) interaction in solid orange (dashed purple). Values of the coefficients $c_1$ and $c_8$ are chosen such that the integral of each rate is normalised to unity. Both the rate and the modulation amplitude are shown in the same arbitrary units.}
    \label{fig:diffrate+amp}
\end{figure}

The fact that different NREFT operators weight the DM velocity distribution in distinct ways implies that their associated recoil rates exhibit different temporal behaviours. This difference in the time dependence of the rate provides a handle to discriminate between different interactions and shows that annual modulation analysis can offer valuable insight into the underlying DM–SM coupling, beyond what can be inferred from the time-averaged spectrum alone. To illustrate this idea, \cref{fig:diffrate+amp} shows the expected differential recoil rate evaluated at March 4th, the time corresponding to the average detector velocity (top panel), together with the associated annual modulation amplitude (bottom panel), for a germanium target direct detection experiment and for two benchmark points. The rate has been computed using \texttt{RAPIDD}~\cite{Cerdeno:2018bty}. The first benchmark, shown as a solid orange curve, corresponds to a DM candidate with mass $m_\chi = 1.00~\mathrm{GeV}$ interacting with SM particles exclusively through the operator $\mathcal{O}_1$, which is velocity independent. As a consequence, the corresponding rate is proportional to the mean inverse velocity, $\eta(v_{\rm min})$.

The second benchmark, displayed as a dashed purple curve, represents a DM candidate with mass $m_\chi = 1.07~\mathrm{GeV}$ whose interaction with the SM is described by the velocity-dependent operator $\mathcal{O}_8$. Its mass has been chosen such that its time-averaged recoil spectrum best reproduces that of the first benchmark. In this case, the recoil rate is controlled by the combination $\tilde\eta(v_{\rm min})-v_{\rm min}^2\,\eta(v_{\rm min})$ of \cref{eq:etaperp}. The differential rate and the modulation amplitude are shown in arbitrary units, having chosen $c_1$ and $c_8$ such that the corresponding rates are normalised to one. Different choices of these coefficients would only rescale the overall normalization of the signal, without affecting its spectral or temporal shape, since the differential rate associated with a single given operator satisfies ${dR/dE_R}|_{\mathcal{O}_i} \propto |c_i|^2$.

The top panel clearly illustrates that, despite the very different underlying interactions, the differential recoil rates predicted for the two benchmark points are nearly indistinguishable, making it very difficult to determine which one is responsible for a potential signal based on spectral information alone. On the other hand, we can see in the bottom panel that the annual modulation amplitudes display clearly distinct behaviours, directly tracing back to the different velocity dependence of the operators $\mathcal{O}_1$ and $\mathcal{O}_8$. For $\mathcal{O}_1$ the modulation changes sign at $E_R\simeq13$~eV, corresponding to $v_\text{min}\simeq200$~km/s, whereas for $\mathcal{O}_8$ it is positive at all energies. Most of the difference between the two amplitudes lies below $E_R\sim40$~eV. A detector with a higher threshold would only access the region where both amplitudes are positive and similar in shape, which illustrates the importance of low thresholds for this discrimination. This highlights the ability of annual modulation analysis to lift degeneracies in the interpretation of a potential signal and to provide sensitivity to the underlying nature of the DM–SM interaction that would otherwise remain hidden in the time-averaged rate.

Note, however, that the annually modulated component of the direct detection signal is generically much smaller than the time-averaged rate (typically a few per cent for heavy DM), which makes its experimental observation intrinsically challenging. In searches for heavier DM (above $\sim10$~GeV), this difficulty is further enhanced by the fact that current experiments primarily pursue sensitivity by increasing their exposure. As a consequence, even in the event of a positive detection, the expected signal would typically consist of a relatively small number of events, making a statistically meaningful study of the sub-leading, time-dependent component of the rate particularly difficult.

In contrast, experiments searching for light DM adopt a complementary approach by lowering their energy thresholds, which enhances their sensitivity to low-mass candidates. In this regime, a potential signal could yield a comparatively large number of recoil events, making it feasible to exploit the modulated component of the rate in addition to the time-averaged spectrum. This makes annual modulation particularly relevant for low-threshold experiments such as SuperCDMS, where the time dependence of a signal could become a powerful tool to probe the nature of the DM interaction.

\section{Models with velocity-dependent interactions} \label{sec:models}

Which NREFT operator dominates the scattering rate in direct detection is fixed by the Lorentz structure of the DM and SM currents in the underlying theory (see Refs.~\cite{Dent:2015zpa,Kumar:2013iva,DelNobile:2018dfg} for systematic classifications). In most models this is $\mathcal{O}_1$. Scalar mediators, including the Higgs portal, and vector mediators coupled vectorially to Dirac DM generate it at leading order. Its rate is coherently enhanced, $\propto A^2$, and carries no velocity suppression. Velocity-dependent operators are therefore usually regarded as subleading corrections, since their contribution is suppressed by $|\vec v^\perp|^2\sim10^{-6}$. This argument only holds if $c_1$ is non-zero. There are well motivated scenarios in which a symmetry forces $c_1$ to vanish at leading order, so that a velocity-dependent operator dominates the signal. In this section we describe some of the most relevant ones.

\paragraph{Axial DM currents and a vector portal.}
Consider a fermionic DM particle, $\chi$, coupled to SM quarks through a neutral vector mediator $Z'$, with mass $m_{Z'}$. Following the notation of Ref.~\cite{Dent:2015zpa}, we write
\begin{equation} \label{eq:L_Zprime}
    \mathcal{L}\supset -Z'_\mu\left(\lambda_3\,\bar\chi\gamma^\mu\chi+\lambda_4\,\bar\chi\gamma^\mu\gamma^5\chi\right)-Z'_\mu\sum_q h_3^q\,\bar q\gamma^\mu q\, .
\end{equation}
For momentum transfers well below the mediator mass, integrating out $Z'$ gives
\begin{equation} \label{eq:NR_coeffs}
    c_1^N=-\frac{\lambda_3 h_3^N}{m_{Z'}^2}\, ,\qquad c_8^N=c_9^N=-\frac{2\lambda_4 h_3^N}{m_{Z'}^2}\, ,
\end{equation}
with $h_3^p=2h_3^u+h_3^d$ and $h_3^n=h_3^u+2h_3^d$. The vector current counts valence quarks, so no further nucleon form factors are needed. Whenever $\lambda_3\neq0$, the vector DM current dominates and the signal is $\mathcal{O}_1$-like. 

If $\chi$ is a Majorana fermion, however, its vector current vanishes identically, $\bar\chi\gamma^\mu\chi=0$. Then $\lambda_3=0$ and only $\mathcal{O}_8$ and $\mathcal{O}_9=i\vec S_\chi\cdot(\vec S_N\times\vec q/m_N)$ are generated, with equal coefficients. Of the two, $\mathcal{O}_8$ dominates the rate by far. It couples to the coherent response $F_M$, which is enhanced by $A^2$. The operator $\mathcal{O}_9$ couples only to the nuclear spin, receiving contributions only from isotopes with non-zero spin (such as $^{73}$Ge; it vanishes for $^{28}$Si), and is further suppressed by $q^2/m_N^2$. For the targets and masses considered here, its contribution, including the interference with $\mathcal{O}_8$, is below the per cent level, and we neglect it in the following.

The mediator can be the gauge boson of a new $U(1)'$ under which quarks carry a vector charge. Some examples include:
\begin{itemize}
    \item Gauged baryon number, $U(1)_B$, gives $h_3^u=h_3^d=g_B/3$, hence $h_3^p=h_3^n=g_B$. Its gauge anomalies must be cancelled by additional fermions~\cite{Duerr:2013dza}, which leads to strong constraints on light $Z'$ bosons~\cite{Dror:2017ehi}.
    \item $U(1)_{B-L}$ gives the same quark couplings and is anomaly-free once right-handed neutrinos are included. It is one of the few anomaly-free gauge extensions that require no new chiral fermions beyond right-handed neutrinos~\cite{Bauer:2020itv}.

    \item A dark photon, kinetically mixed with the photon~\cite{Fabbrichesi:2020wbt}, inherits the electromagnetic current, $h_3^p=\varepsilon e$ and $h_3^n=0$. The nuclear response is then weighted by $Z^2$ instead of $A^2$. This changes the normalization of the signal but not its spectral or temporal shape.
\end{itemize}

A Majorana fermion cannot carry a vector charge under $U(1)'$. It can, however, couple axially if its mass is generated by the vacuum expectation value of a dark Higgs that also breaks $U(1)'$~\cite{Kahlhoefer:2015bea,Duerr:2016tmh}. Gauge invariance and perturbative unitarity then constrain the DM mass in terms of the mediator mass and the axial coupling~\cite{Kahlhoefer:2015bea}.\footnote{The dark Higgs can mix with the SM Higgs and thereby induce $\mathcal{O}_1$ through scalar exchange. Here we assume that this mixing is small enough for $\mathcal{O}_8$ to dominate.} The same situation arises for a Dirac fermion whose $U(1)'$ charge is purely axial, \textit{i.e.} with opposite charges for its two chiral components. Then $\lambda_3=0$ by construction, the DM mass must again be generated by a dark Higgs, and $\mathcal{O}_8$ dominates. For a dark-photon mediator, the resulting suppression of the direct detection rate opens up wide regions of parameter space compatible with the relic abundance and with collider searches~\cite{Wang:2025cth}.

This scenario is particularly well motivated in the sub-GeV regime. For $m_\chi<m_{Z'}$, DM annihilates through the $s$-channel mediator into SM fermions. With an axial DM current and a vector SM current this annihilation is $p$-wave, $\sigma v\propto v^2$~\cite{Berlin:2014tja}. A thermal relic of this kind therefore evades the CMB bounds on energy injection at recombination. Those bounds exclude $s$-wave thermal relics below $m_\chi\sim10$~GeV~\cite{Slatyer:2015jla,Planck:2018vyg}, and they apply in particular to the Dirac fermion with a vector coupling that generates $\mathcal{O}_1$. For Dirac DM coupled to a dark photon, the combination of collider, direct and indirect detection searches leaves a thermal relic at the GeV scale viable only in narrow windows near the resonance, $m_\chi\simeq m_{Z'}/2$~\cite{Alonso-Gonzalez:2025xqg}. In this sense, the Lorentz structure that leads to $\mathcal{O}_8$ in direct detection is, if anything, the better motivated one for light thermal DM coupled through a vector portal. 

The mediator itself is constrained by searches for light vector bosons at colliders, beam dumps and high-intensity experiments, as well as by astrophysical and cosmological observations, for the dark photon~\cite{Fabbrichesi:2020wbt}, gauged $B-L$~\cite{Bauer:2018onh} and gauged baryon number~\cite{Dror:2017ehi}. For sub-GeV Majorana DM annihilating through a dark photon, these searches still leave open a range of couplings compatible with a thermal relic~\cite{Izaguirre:2015yja}.

\paragraph{Anapole DM.}
A Majorana fermion has no electric charge, no charge radius and no electric or magnetic dipole moment. Its only electromagnetic form factor is the anapole moment~\cite{Ho:2012bg,Ibarra:2022nzm},
\begin{equation}
    \mathcal{L}\supset\frac{g_{\mathcal{A}}}{\Lambda^2}\,\bar\chi\gamma^\mu\gamma^5\chi\,\partial^\nu F_{\mu\nu}\, .
\end{equation}
At low momentum transfer this is an axial DM current coupled to the electromagnetic current of the nucleus, generating $\mathcal{O}_8$ through the nuclear charge and $\mathcal{O}_9$ through the nucleon magnetic moments~\cite{DelNobile:2018dfg}. Even if DM interacts with the SM only electromagnetically, a Majorana candidate therefore produces an $\mathcal{O}_8$-dominated signal.

Anapole DM is, however, strongly constrained independently of direct detection. Since the anapole couples DM to the photon, light $\chi$ can be pair-produced at colliders and in high-intensity electron-beam experiments~\cite{Gao:2013vfa,Alves:2017uls,Chu:2018qrm}, and DM captured through its electromagnetic interactions can heat white dwarfs~\cite{Ibarra:2026otc}. In the sub-GeV range, the combination of accelerator searches with precision, astrophysical and cosmological observables excludes an anapole $\chi$ that makes up all of the DM with a standard freeze-out abundance~\cite{Chu:2018qrm}. Direct detection limits on the anapole moment, including the Migdal effect, are given in Ref.~\cite{Ibarra:2024mpq}. Anapole DM in this mass range therefore requires a non-thermal production mechanism. We include it here mainly as an illustration that $\mathcal{O}_8$ arises from the minimal electromagnetic interaction of a Majorana fermion, while the vector-portal scenario above provides the better-motivated realization for light thermal DM.

\paragraph{Other velocity-dependent operators.}
Velocity-dependent interactions also arise in other ways~\cite{Dent:2015zpa,Kumar:2013iva,DelNobile:2018dfg}:
\begin{itemize}
    \item $\mathcal{O}_7=\vec S_N\cdot\vec v^\perp$ is generated by a vector mediator with axial couplings to quarks and vector couplings to Dirac or complex scalar DM.
    \item $\mathcal{O}_5$ is generated by a magnetic dipole moment, together with $\mathcal{O}_1$, $\mathcal{O}_4$ and $\mathcal{O}_6$.
\end{itemize}
These cases differ from $\mathcal{O}_8$ in an important way. $\mathcal{O}_7$ couples only to the nuclear spin, so it lacks the $A^2$ enhancement and its spectrum is not degenerate with that of $\mathcal{O}_1$. $\mathcal{O}_5$ always comes with velocity-independent operators. $\mathcal{O}_8$ is the only velocity-dependent operator that is generated dominantly and couples to the coherent response $F_M$, the same as $\mathcal{O}_1$. As shown in \cref{sec:v_dependent_interactions}, this is what allows it to mimic the $\mathcal{O}_1$ spectrum at a slightly different DM mass.

\medskip

Because of the $|\vec v^\perp|^2$ suppression, an $\mathcal{O}_8$ signal with the same number of events as an $\mathcal{O}_1$ signal requires $c_8/c_1\sim10^3$. In terms of \cref{eq:NR_coeffs}, the axial scenario then needs a coupling $\lambda_4$ about $10^3$ times larger than the vector coupling $\lambda_3$ of the vector scenario with the same mediator. Equivalently, it needs a mediator about $30$ times lighter. For light DM this is not an obstacle. For $m_\chi\lesssim1$~GeV the momentum transfer in Ge and Si is at most a few MeV, so the contact description of \cref{eq:NR_coeffs} remains valid for mediators down to the tens of MeV.\footnote{Two insertions of the axial DM current also generate the spin-independent operator $\mathcal{O}_1$ at one loop~\cite{Haisch:2013uaa,Chao:2019lhb}. We assume that the mediator is light enough that this loop contribution stay small~\cite{Kannike:2026qyl}, so that the tree-level $\mathcal{O}_8$ contribution dominates.}

In summary, $\mathcal{O}_8$ is the leading interaction whenever the DM couples axially to a vector portal ($U(1)_B$, $U(1)_{B-L}$, dark photon), as is necessarily the case for a Majorana fermion. It is not an exotic possibility. The two scenarios of \cref{eq:L_Zprime} share the mediator and its couplings to quarks and differ only in the DM current. They give a clean benchmark: a vector DM current produces an $\mathcal{O}_1$ signal, while an axial one, which is the only possibility for a Majorana fermion and can also be realized for a Dirac fermion with chiral charges, produces an $\mathcal{O}_8$ signal. Identifying an $\mathcal{O}_8$-like signal would therefore reveal the axial nature of the DM coupling to the mediator. In what follows we work at the level of the NREFT: we compare an $\mathcal{O}_1$ signal with the best-fit $\mathcal{O}_8$ interpretation, leaving the coefficients free, so that our results apply to any model in which one of these two operators dominates.

\section{Discriminating $\mathcal{O}_1$ from $\mathcal{O}_8$ with annual modulation} \label{sec:results}

If a future positive detection in a light DM direct detection experiment is compatible with both a velocity-independent and a velocity-dependent operator reconstruction, a time-dependent analysis could be the key to determining the phenomenology behind the measurement. In order to illustrate this, in this section we quantify how much the time dependence of the rate helps to distinguish an $\mathcal{O}_1$ signal from its $\mathcal{O}_8$ mimic in a realistic experimental setup. We focus on SuperCDMS SNOLAB and its proposed upgrades, which combine eV-scale thresholds with exposures large enough to collect tens of thousands of signal events from light DM in the region still allowed by current limits. We first describe the experimental setup and the statistical analysis, and then present our results.

\subsection{Experimental setup} \label{sec:scdms}

SuperCDMS SNOLAB~\cite{SuperCDMS:2016wui} uses cryogenic germanium and silicon crystals instrumented with phonon sensors. Its initial payload contains two types of detectors. The iZIP detectors measure both the phonon and the ionization signals at a small bias voltage, which allows electron recoils (ER) to be distinguished from nuclear recoils. The HV detectors are operated at a bias of $\sim100$~V. The charge carriers drifting through the crystal then produce additional phonons in proportion to the ionization (the Neganov-Trofimov-Luke effect~\cite{Neganov:1985khw,Luke:1988xcw}), which amplifies the signal and lowers the threshold at the price of losing ER/NR discrimination. We consider the four detector types of the initial payload (Ge and Si, HV and iZIP), with the exposures of Ref.~\cite{SuperCDMS:2022kse}.

Ref.~\cite{SuperCDMS:2022kse} gives the phonon resolution $\sigma_\text{ph}$ of each detector, but not the analysis thresholds. Following Ref.~\cite{SuperCDMS:2016wui}, we take the threshold in total phonon energy, $E_\text{ph}$, as the larger of $7\sigma_\text{ph}$, which keeps noise triggers negligible, and $e\Delta V$, the phonon energy produced by a single electron--hole pair drifting across the bias voltage $\Delta V$, which suppresses leakage-current events. The threshold is converted into nuclear-recoil energy by inverting
\begin{equation} \label{eq:Eph}
    E_\text{ph}=E_R\left[1+Y(E_R)\,\frac{e\Delta V}{\varepsilon_{\rm eh}}\right]\, ,
\end{equation}
where $Y(E_R)$ is the ionization yield, $\varepsilon_{\rm eh}=3.0$~eV (Ge) and $3.82$~eV (Si) is the mean energy needed to create an electron--hole pair, and $\Delta V=100$~V (HV), $6$~V (Ge iZIP) and $8$~V (Si iZIP). For Ge HV and for both iZIP detectors the threshold is $7\sigma_\text{ph}$, and we use the Lindhard yield~\cite{Lindhard:1963}, set to zero below 40~eV for Ge as in Ref.~\cite{SuperCDMS:2016wui}. For Si HV the threshold is $e\Delta V=100$~eV, which corresponds to $E_\text{th}=78$~eV with the Si yield model of Ref.~\cite{SuperCDMS:2016wui}, based on measurements by DAMIC~\cite{Chavarria:2016xsi}.

Ref.~\cite{SuperCDMS:2022kse} discusses future payloads for the SuperCDMS SNOLAB facility based on detectors operated without bias voltage (0V). In these detectors the full recoil energy is read out as phonons, so no ionization yield enters and the threshold is set directly by the phonon resolution, $E_\text{th}=7\sigma_\text{ph}$. Three scenarios of increasingly better resolution are considered, labelled Upgrades~A, B and C, each with 10~cm${}^ 3$ Ge and Si detectors and 1~cm${}^3$ Si detectors. To illustrate the effect of a larger exposure, we also consider a payload 20 times larger than that of Upgrade~C, with the same detectors (``Upgrade~C~$20\times$''). The parameters of all configurations are listed in \cref{tab:detectors}.

\begin{table}[t]
    \centering
    \begin{tabular}{llccc}
        \toprule
        Experiment & Detector & $E_\text{th}$ [eV] & $\epsilon$ [kg\,yr] & $m_\text{kin}$ [GeV] \\
        \midrule
        \multirow{4}{*}{SuperCDMS SNOLAB} & Ge HV   & 48.4 & 36  & 0.48 \\
                                          & Si HV   & 78   & 7.8 & 0.38 \\
                                          & Ge iZIP & 180  & 45  & 0.94 \\
                                          & Si iZIP & 99   & 3.9 & 0.43 \\
        \midrule
        \multirow{3}{*}{Upgrade A} & Ge 10 cm${}^3$ & 31.5 & 26   & 0.39 \\
                                   & Si 10 cm${}^3$ & 17.5 & 12   & 0.18 \\
                                   & Si 1 cm${}^3$  & 3.5  & 0.42 & 0.081 \\
        \midrule
        \multirow{3}{*}{Upgrade B} & Ge 10 cm${}^3$ & 10.5 & 26   & 0.22 \\
                                   & Si 10 cm${}^3$ & 4.9  & 12   & 0.095 \\
                                   & Si 1 cm${}^3$  & 0.91 & 0.42 & 0.041 \\
        \midrule
        \multirow{3}{*}{Upgrade C} & Ge 10 cm${}^3$ & 0.98  & 26   & 0.068 \\
                                   & Si 10 cm${}^3$ & 0.49  & 12   & 0.030 \\
                                   & Si 1 cm${}^3$  & 0.091 & 0.42 & 0.013 \\
        \bottomrule
    \end{tabular}
    \caption{Detector configurations considered in this work: nuclear-recoil energy threshold $E_\text{th}$, exposure $\epsilon$ and kinematic threshold mass $m_\text{kin}$. The Upgrade~C~$20\times$ payload has the same detectors as Upgrade~C and 20 times its exposure~\cite{SuperCDMS:2022kse}.}
    \label{tab:detectors}
\end{table}

The expected number of events in each energy bin is computed with \cref{eq:Nk}, using a Gaussian energy resolution of constant width $\sigma_E$ and an efficiency that rises smoothly from zero to one around the threshold, over an energy range comparable to the resolution. For the 0V detectors $\sigma_E=\sigma_\text{ph}$. For the HV and iZIP detectors we take $\sigma_E=E_\text{th}/7$, except for Si~HV, where $\sigma_E=10$~eV. The energy bins are of the order of the resolution near threshold and become logarithmic at higher energies.

For the SuperCDMS SNOLAB detectors we use the background spectra of Ref.~\cite{SuperCDMS:2016wui}. The backgrounds of the 0V upgrades are not given in tabulated form in Ref.~\cite{SuperCDMS:2022kse}, so we use a simple model with the two components that dominate at low energies there: coherent elastic neutrino--nucleus scattering (CE$\nu$NS)~\cite{Freedman:1973yd} of solar neutrinos~\cite{Vinyoles:2016djt}, whose dominant proton--proton chain component extends up to $\sim13$~eV in Si and $\sim5$~eV in Ge, and a continuum of electron recoils. We normalise the latter such that our projected sensitivity reproduces the official one of Ref.~\cite{SuperCDMS:2022kse} far above threshold. The details of the model and of this comparison are given in Appendix~\ref{app:background}. All backgrounds are assumed to be constant in time.

For each detector, we define the kinematic threshold mass $m_\text{kin}$ as the DM mass whose maximum recoil energy equals the threshold, $2\mu_T^2v_\text{max}^2/m_T=E_\text{th}$, with $v_\text{max}=v_\text{esc}+v_\text{obs}\simeq800$~km/s. Below $m_\text{kin}$ no recoil reaches the threshold, and the only observable events are recoils below threshold pushed upwards by the tail of the energy resolution. These depend on the details of the detector response far from its core and on the extreme tail of the velocity distribution, so we do not show results for $m_\chi<m_\text{kin}$. For $m_\chi\ll m_T$ the maximum recoil energy scales as $m_\chi^2/m_T$, so $m_\text{kin}\propto\sqrt{m_T E_\text{th}}$. Its values are listed in \cref{tab:detectors}.

\subsection{Statistical analysis} \label{sec:analysis}

We ask the following question: if the true interaction is $\mathcal{O}_1$, with which significance can an experiment reject the hypothesis that the signal is due to $\mathcal{O}_8$? Since $\mathcal{O}_8$ can mimic the $\mathcal{O}_1$ spectrum at a slightly different DM mass, the $\mathcal{O}_8$ hypothesis must be tested at its best fit, i.e., allowing its mass and coupling to take any value.

We divide the data of each detector into energy bins and into 12 time bins of one month, with the exposure equally distributed among them. The expected number of events in energy bin $k$ and time bin $j$, $N_{kj}$, is computed with \cref{eq:Nk}, evaluating the rate at the centre of the time bin. As data we take the expected numbers of events for an $\mathcal{O}_1$ signal plus background, $n_{kj}=N_{kj}^{(1)}+B_{kj}$, without statistical fluctuations. With this choice, known as the Asimov data set, the significance obtained below is the median significance that would be found over many repetitions of the experiment~\cite{Cowan:2010js}: half of the experiments would find a larger significance, and half a smaller one. We parametrize the $\mathcal{O}_1$ signal by the DM mass $m_\chi$ and the SI DM--nucleon cross section,
\begin{equation} \label{eq:sigmaSI}
    \sigma_\text{SI}^N=\frac{\mu_N^2\,(c_1^N)^2}{\pi}\, ,
\end{equation}
with $\mu_N$ the DM--nucleon reduced mass and $c_1^p=c_1^n$.

We fit these data with the $\mathcal{O}_8$ hypothesis, $\mu_{kj}=N_{kj}^{(8)}(m_8,c_8)+B_{kj}$, where the DM mass $m_8$ and the coefficient $c_8$ are free parameters. We use the Poisson likelihood ratio~\cite{Baker:1983tu}:
\begin{equation} \label{eq:chi2}
    \chi^2(m_8,c_8)=2\sum_{k,j}\left[\mu_{kj}-n_{kj}+n_{kj}\ln\frac{n_{kj}}{\mu_{kj}}\right]\, ,
\end{equation}
which is valid for any number of events per bin, and minimize it over $m_8$ and $c_8$. The minimum, $\chi^2_\text{min}$, measures how badly the best $\mathcal{O}_8$ interpretation describes the $\mathcal{O}_1$ signal. The median significance with which $\mathcal{O}_8$ is rejected is then~\cite{Cowan:2010js}
\begin{equation} \label{eq:Z}
    Z=\sqrt{\chi^2_\text{min}}\, ,
\end{equation}
and we require $Z=3$ to claim that the two operators can be distinguished.

To quantify the information carried by the annual modulation, we perform the same analysis in two ways. In the \textit{spectrum-only} analysis we add up the events of all time bins, $n_k=\sum_jn_{kj}$, and use only the time-integrated recoil spectrum. In the \textit{spectrum~+~time} analysis we use all bins $(k,j)$. The $\chi^2$ of the spectrum~+~time analysis is the sum of the spectrum-only $\chi^2$ and a term that compares only how the events of each energy bin are distributed over the year. Including the time information can therefore only increase the significance, and the difference between the two analyses isolates the contribution of the annual modulation.

\subsection{Results} \label{sec:res}

\begin{figure}[t!]
    \centering
    \includegraphics[width=0.85\linewidth]{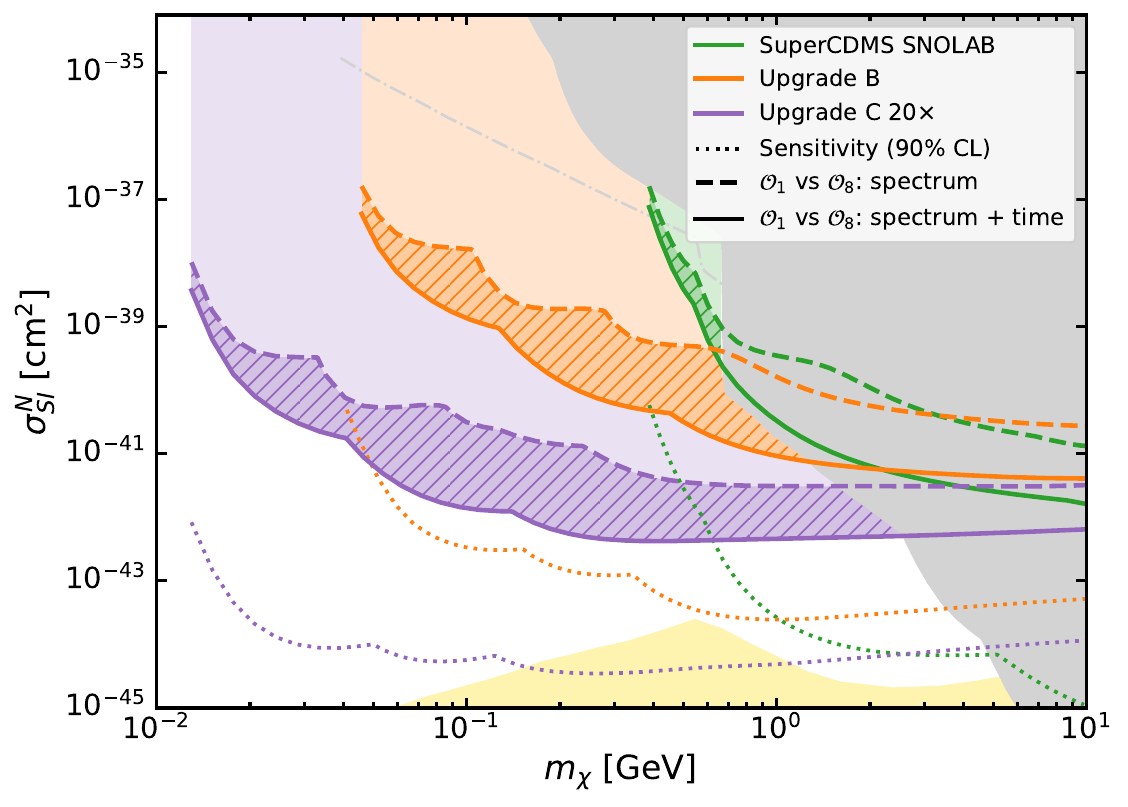}
    \caption{Discrimination between $\mathcal{O}_1$ and $\mathcal{O}_8$ in the $(m_\chi,\sigma_{\rm SI}^N)$ plane for SuperCDMS SNOLAB (green), the 0V Upgrade~B (orange) and the 0V Upgrade~C with a $20\times$ larger payload (purple). For each experiment, we show the cross section above which an $\mathcal{O}_1$ signal allows the best-fit $\mathcal{O}_8$ interpretation to be rejected with a median significance $Z=3$, using the time-integrated recoil spectrum alone (dashed lines) and the full spectrum~+~time information (solid lines). In the shaded regions the two operators can be distinguished with the spectrum alone, while in the hatched bands they can only be distinguished thanks to the annual modulation. Dotted lines show the projected 90\% CL exclusion sensitivity, computed with the same detector response and backgrounds. Each curve is the envelope over all the detectors of the experiment. The grey region is excluded by current limits from CRESST-III~\cite{CRESST:2019jnq,CRESST:2022lqw,CRESST:2024cpr}, CDMSlite~\cite{SuperCDMS:2018gro}, NEWS-G~\cite{NEWS-G:2017pxg}, DarkSide-50~\cite{DarkSide-50:2025lns}, XENONnT~\cite{XENON:2024hup}, PandaX-4T~\cite{PandaX:2025rrz}, LZ~\cite{LZ:2025igz} and earlier results compiled in Ref.~\cite{SuperCDMS:2016wui}; the grey dash-dotted line is the envelope of the limits based on the Migdal effect from XENON1T~\cite{XENON:2019zpr} and DarkSide-50~\cite{DarkSide:2022dhx}. The light-yellow region is the neutrino fog for a silicon target~\cite{SuperCDMS:2022kse}.}
    \label{fig:parameter_space}
\end{figure}

\cref{fig:parameter_space} summarises our main result in the usual $(m_\chi,\sigma_\text{SI}^N)$ plane. For each experiment we show the cross section above which an $\mathcal{O}_1$ signal can be distinguished from its best $\mathcal{O}_8$ mimic at $Z=3$, using the spectrum alone (dashed lines) or the full spectrum~+~time information (solid lines). For SuperCDMS SNOLAB (green) and its upgrades B (orange) and C~$20\times$ (purple), each curve is the envelope of the detectors of the experiment, and the kinks correspond to changes of the best detector. The curves start at the smallest kinematic threshold mass of each experiment.

In all cases, the time information lowers the cross section where discrimination is possible. The shaded bands between dashed and solid lines are the regions where an $\mathcal{O}_1$ signal can be distinguished from $\mathcal{O}_8$ only thanks to the annual modulation. They span about one order of magnitude in cross section: the ratio between the cross sections needed with the spectrum alone and with spectrum~+~time ranges from 2--3 to 20--30, depending on the experiment and on the DM mass. The gain is smallest just above the kinematic threshold mass and largest at intermediate masses, as discussed below.

Most of the parameter space where the two operators can be distinguished above $m_\chi\simeq0.7$~GeV is already excluded by current limits, mainly by DarkSide-50 and, at larger masses, by the xenon experiments. For SuperCDMS SNOLAB, discrimination is possible only in a narrow window, $0.39~\text{GeV}\lesssim m_\chi\lesssim0.67$~GeV, with $\sigma_\text{SI}^N\sim10^{-40}$--$10^{-37}$~cm$^2$, where the time information reduces the required cross section only by a factor 2--4. The 0V upgrades open a much wider region. Below $m_\chi\simeq0.7$~GeV their discrimination curves lie at least two orders of magnitude below the strongest current limits, including those based on the Migdal effect, and below $m_\chi\simeq0.04$~GeV there are no limits at all. In this region an $\mathcal{O}_1$ signal could be distinguished from $\mathcal{O}_8$ for cross sections down to $\sim2\times10^{-41}$~cm$^2$ in Upgrade~B and $\sim4\times10^{-43}$~cm$^2$ in Upgrade~C~$20\times$, while the spectrum alone requires cross sections about an order of magnitude larger. Above $0.7$~GeV, the time information also extends the mass range that remains open: for Upgrade~B, discrimination between 0.7 and 1.2~GeV is only possible with the time information, and for Upgrade~C~$20\times$ the same happens between 1.6 and 2.5~GeV.

\begin{figure}[t!]
    \centering
    \includegraphics[width=0.8\linewidth]{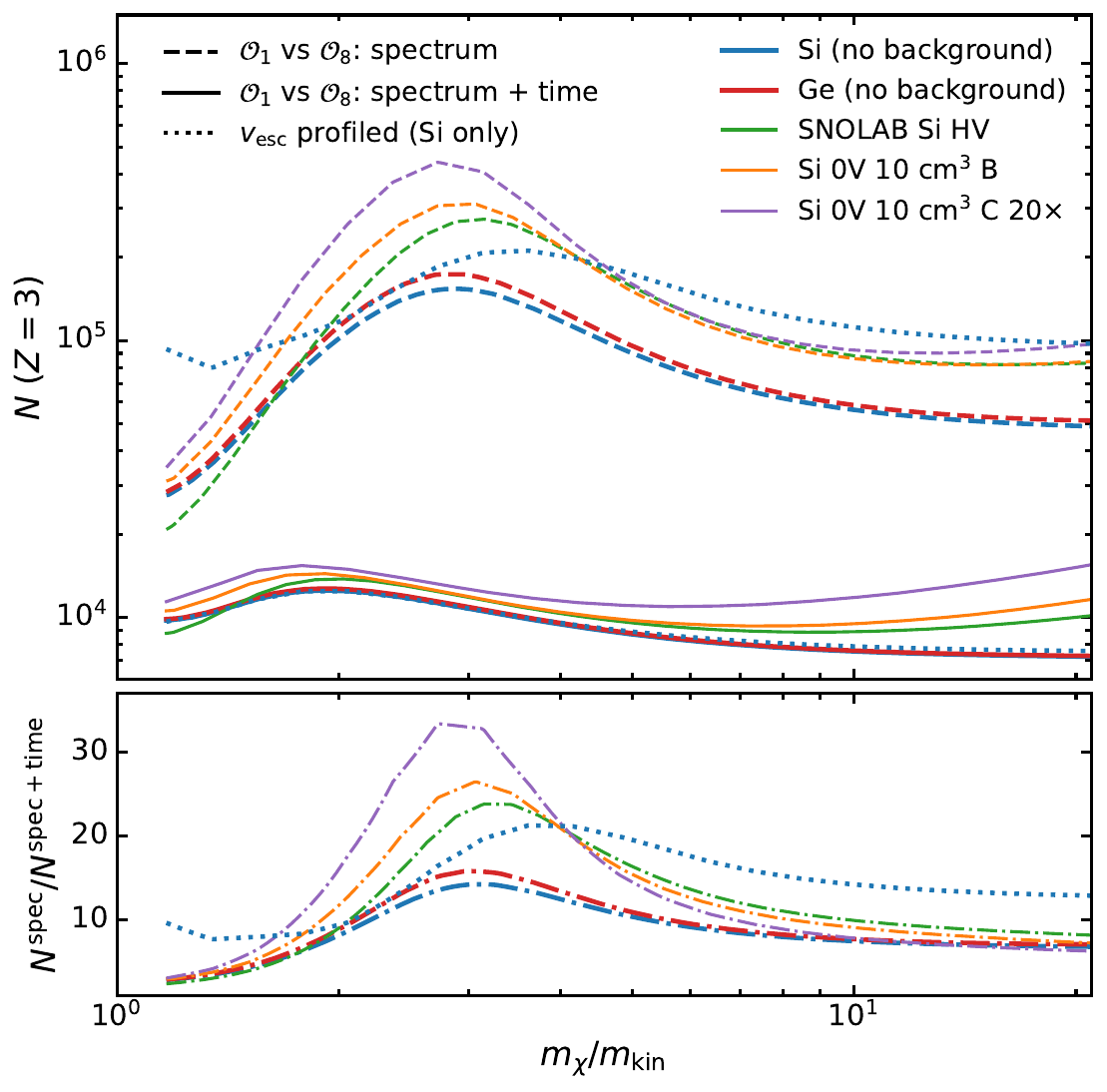}
    \caption{Upper panel: number of $\mathcal{O}_1$ signal events above threshold needed to reject the best-fit $\mathcal{O}_8$ interpretation with a median significance $Z=3$, as a function of $m_\chi/m_{\rm kin}$, using the time-integrated spectrum only (dashed) or the spectrum~+~time information (solid). Thick lines: all 0V detectors of Upgrades~A, B and C without background, for Si (blue) and Ge (red). Thin lines: Si detectors of the experiments of \cref{fig:parameter_space}, including their backgrounds. Dotted lines: Si 10~cm${}^3$ detector of Upgrade~C without background, with the escape velocity profiled in the $\mathcal{O}_8$ fit (Gaussian prior of 50~km/s). Lower panel: ratio of the number of events needed without and with time information.}
    \label{fig:universal}
\end{figure}

Finally, the discrimination curves lie two to four orders of magnitude above the projected exclusion sensitivities (dotted lines). This is expected, since excluding a cross section requires only a few signal events, whereas distinguishing two operators that produce almost the same spectrum requires of the order of $10^4$ of them (see \cref{fig:universal}). The discrimination curves also lie more than an order of magnitude above the neutrino fog.

In \cref{fig:universal} we show the number of $\mathcal{O}_1$ signal events above threshold needed to reject $\mathcal{O}_8$ at $Z=3$, as a function of $m_\chi/m_\text{kin}$. The figure contains three kinds of curves. The thick lines are the result for the 0V detectors without background, one curve per target material: as we explain below, in this case all detectors of a given material, from Upgrade~A to Upgrade~C, give the same result. The thin lines show the more realistic case of individual detectors with their backgrounds. We take the Si detector of each experiment of \cref{fig:parameter_space}. Finally, the dotted lines test the robustness of the result against the uncertainty in the escape velocity. In all cases the curves start at $m_\chi\simeq1.2\,m_\text{kin}$: closer to the kinematic threshold the result depends on the tail of the energy resolution and on the extreme tail of the velocity distribution.

Without background, $\chi^2_\text{min}$ grows linearly with the number of signal events, so the number of events needed does not depend on the exposure or on the cross section, but only on the shapes of the $\mathcal{O}_1$ and $\mathcal{O}_8$ signals. These shapes are set by three energy scales: the maximum recoil energy, which for $m_\chi\ll m_T$ scales as $m_\chi^2$, the threshold and the energy resolution. Measured in units of the threshold, they reduce to two dimensionless numbers: the maximum recoil energy, $(m_\chi/m_\text{kin})^2$, and the relative resolution, $\sigma_E/E_\text{th}$. The absolute value of the threshold only sets the unit of energy and does not affect the discrimination. In all 0V detectors the relative resolution is the same, $\sigma_E/E_\text{th}=1/7$, so the number of events needed depends only on $m_\chi/m_\text{kin}$. As a result, all 0V detectors of a given target, from Upgrade~A to Upgrade~C, fall on a single curve within a few per cent, the residual differences coming from the nuclear form factor and from corrections of order $m_\chi/m_T$. The curves for Si and Ge are also very similar.

With the spectrum~+~time information (solid lines), about $10^4$ signal events are enough at all masses: $N\simeq1.0\times10^4$ just above threshold, $1.3\times10^4$ at $m_\chi\simeq2\,m_\text{kin}$ and $7\times10^3$ far above threshold. With the spectrum alone (dashed lines), the number of events needed is $3\times10^4$ just above threshold, peaks at $1.5$--$1.7\times10^5$ around $3\,m_\text{kin}$, where the spectral degeneracy between the two operators is strongest, and decreases to $5\times10^4$ far above threshold. The time information therefore reduces the number of events needed by a factor of about 3 just above threshold, 14--16 around $3\,m_\text{kin}$ and 7 far above threshold (lower panel). Since the number of events is proportional to the product of exposure and cross section, without background these factors translate directly into the reduction of the cross section or of the exposure needed for discrimination.

The background (thin lines) changes this picture only partially. Close to threshold the thin lines approximately follow the background-free curves, since the signal is concentrated in a few energy bins where it dominates over the background. Further from threshold, more events are needed, especially for the largest exposures. When the background dominates, $\chi^2_\text{min}$ grows as $N^2/B$ instead of $N$, with $B$ the number of background events, so the number of events needed grows as $\sqrt{B}$. The background affects the two analyses differently. At intermediate masses, part of the spectral information comes from the sparsely populated region close to the kinematic endpoint, which the background washes out, whereas the time information comes from energies where the signal dominates. The gain from the time information then grows to 20--35. Far above threshold both analyses are dominated by the background and the gain decreases to 7--9.

So far we have assumed that the velocity distribution is perfectly known. Since the spectral information partly relies on the kinematic endpoint, which is set by the escape velocity, we have repeated the analysis for one Si detector without background, leaving $v_\text{esc}$ free in the $\mathcal{O}_8$ fit with a Gaussian prior of width 50~km/s around its nominal value (dotted lines). With the spectrum alone, an $\mathcal{O}_8$ signal with a slightly larger mass and a lower escape velocity, $v_\text{esc}\simeq515$--$535$~km/s, reproduces the $\mathcal{O}_1$ spectrum better. The number of events needed increases by a factor of $\sim3.4$ just above threshold, by about 10\% around $2\,m_\text{kin}$ and by a factor of 2 far above threshold. In contrast, the spectrum~+~time analysis changes by at most 4\%, since the time dependence of the $\mathcal{O}_1$ rate cannot be reproduced in this way. With this source of uncertainty, the time information reduces the number of events needed by a factor of 8--21 at all masses. This test varies only $v_\text{esc}$, with $v_0$ fixed. A full treatment of the halo uncertainties is beyond the scope of this work, but we expect it to strengthen the case for the time information, since the spectral information is the one that relies on the high-velocity tail of the distribution.

Light DM is also sensitive to departures from the SHM in the high-velocity tail of the distribution. In particular, the Large Magellanic Cloud (LMC) is expected to have brought a population of fast DM particles to the solar neighbourhood, which extends the velocity distribution beyond the escape velocity of the SHM~\cite{Besla:2019xbx,Donaldson:2021byu,Smith-Orlik:2023kyl,Reynoso-Cordova:2024xqz,Bozorgnia:2026emp}. The size of this effect is still uncertain and depends on the simulation~\cite{Zhang:2026hmg}. To estimate its impact on our results, we have modelled the LMC contribution as a small Gaussian component added to the SHM, with the velocity distribution of the LMC particles of Ref.~\cite{Donaldson:2021byu}. We have generated $\mathcal{O}_1$ data with this halo for one Si detector and fitted them with $\mathcal{O}_1$ and $\mathcal{O}_8$ assuming the SHM, with $v_\text{esc}$ free as above. With the spectrum alone, the excess of events at high recoil energies due to the LMC is partly reproduced by $\mathcal{O}_8$, which gives more weight to fast particles, so for DM masses close to $m_{\rm kin}$ the fit can favour $\mathcal{O}_8$ even though the signal is due to $\mathcal{O}_1$. Since the $\mathcal{O}_1$ fit remains acceptable, this misidentification would go unnoticed. With the spectrum~+~time information, instead, $\mathcal{O}_1$ is still preferred with a significance close to that obtained with the SHM, except for masses just above $m_{\rm kin}$, since $\mathcal{O}_8$ cannot reproduce the high-energy excess without spoiling the time dependence of the signal. This supports the conclusion that the time information is more robust than the spectral one against uncertainties in the high-velocity tail of the distribution. A detailed study of the impact of the LMC, which would require treating its contribution as a free parameter and comparing different simulations, is beyond the scope of this work.

\section{Conclusions} \label{sec:conclusions}

If a light DM signal is observed in a direct detection experiment, one of the first questions will be which interaction produces it. The recoil spectrum alone may not answer it: since a change in the DM mass rescales the velocities probed at each recoil energy, a velocity-dependent operator can reproduce the spectrum of a velocity-independent one almost exactly for a slightly different DM mass. This degeneracy does not extend to the annual modulation. As the Earth moves around the Sun, the DM velocity distribution seen by the detector changes, and velocity-dependent interactions, which give more weight to fast particles, respond differently to this change. The time dependence of the signal can therefore distinguish interactions that the recoil spectrum cannot.

We have quantified this for the operator $\mathcal{O}_8$, which mimics the spectrum of the standard SI interaction, $\mathcal{O}_1$, in SuperCDMS SNOLAB and its proposed zero-voltage upgrades. With the spectrum alone, rejecting the best-fit $\mathcal{O}_8$ interpretation of an $\mathcal{O}_1$ signal with a median significance $Z=3$ requires between $3\times10^4$ and $1.7\times10^5$ signal events, depending on the DM mass. With the time information, about $10^4$ events are enough at all masses, between 3 and 16 times fewer, and up to 35 times fewer when backgrounds are included. Without background, these numbers depend only on the ratio between the DM mass and the kinematic threshold mass, so they apply to all the 0V detectors. A first test in which the escape velocity is left free in the fit suggests that the spectral information, which partly relies on the kinematic endpoint, is also more sensitive to the uncertainties in the velocity distribution than the time information. A simple model of the DM brought by the Large Magellanic Cloud points in the same direction: if it is ignored, the spectrum alone can favour $\mathcal{O}_8$ for an $\mathcal{O}_1$ signal, whereas the spectrum~+~time analysis is much less affected.

Signals of this size are still allowed in the sub-GeV range. Above $m_\chi\simeq0.7$~GeV current limits exclude most of the region where the discrimination is possible, and SuperCDMS SNOLAB could only distinguish the two operators for $0.39~\text{GeV}\lesssim m_\chi\lesssim0.67$~GeV. The zero-voltage upgrades open a much wider region below $0.7$~GeV, down to cross sections of $\sim2\times10^{-41}$~cm$^2$ (Upgrade~B) and $\sim4\times10^{-43}$~cm$^2$ (Upgrade~C~$20\times$), with a band of about one order of magnitude in cross section where only the annual modulation can tell the two operators apart. The time dependence of the rate should therefore be part of the analysis of any future light DM signal.

\section*{Acknowledgments}

We would like to thank Andres D. Perez. We acknowledge support from the Spanish Agencia Estatal de Investigaci\'on through the grant PID2024-155874NB-C22 (TheDeAs) and CEX2025-001574-S, funded by MICIU/AEI/10.13039/501100011033 within the research line Origin and Composition of the Universe: Astroparticles and Cosmology (Astro/Cosmo). DC also acknowledges funding from the CSIC–Fundación Carolina mobility programme (CAROL26038) and thanks Instituto Balseiro for their hospitality during the completion of this work. We have made use of Claude to produce code and double check figures supporting this work.

\appendix

\section{Background model for the 0V detectors} \label{app:background}

The projected sensitivities of the 0V upgrades in Ref.~\cite{SuperCDMS:2022kse} include backgrounds, but their spectra are shown only for one detector (Si 1~cm$^3$, Upgrade~C) and are not given in tabulated form. We therefore use a simple model with the two components that dominate at the relevant energies, and fix its normalization by requiring that it reproduces the official sensitivities. Since 0V detectors measure the total phonon energy, electron and nuclear recoils of the same energy give the same signal, and both components can be written directly as a function of $E_R$. Like Ref.~\cite{SuperCDMS:2022kse}, the model does not include the low-energy excess observed in cryogenic detectors.

The first component is CE$\nu$NS of solar neutrinos, which we compute with the SM coherent cross section~\cite{Freedman:1973yd},
\begin{equation} \label{eq:cevns}
    \frac{dR_\nu}{dE_R}=N_T\sum_\nu\int dE_\nu\,\frac{d\Phi_\nu}{dE_\nu}\,\frac{G_F^2\,m_T}{4\pi}\,Q_W^2\left(1-\frac{m_TE_R}{2E_\nu^2}\right)\, ,
\end{equation}
with
\begin{equation}
    Q_W=N-\left(1-4\sin^2\theta_W\right)Z\, .
\end{equation}
$N_T$ is the number of target nuclei per unit mass and $N$ and $Z$ are their neutron and proton numbers. The nuclear form factor is set to one, which is a good approximation at these momentum transfers. We include the pp, $^7$Be and pep neutrinos, with the fluxes of the B16-GS98 solar model~\cite{Vinyoles:2016djt}. The pp neutrinos dominate and produce recoils up to 13.5~eV in Si and 5.2~eV in Ge. Below a few eV the rate is $\simeq2$~events/(kg\,day\,keV) in Si, in agreement with Ref.~\cite{SuperCDMS:2022kse}, and about one order of magnitude larger in Ge, as expected from the $N^2$ scaling of the coherent cross section.

The second component accounts for all other backgrounds. It is dominated by electron recoils from radiogenic and cosmogenic contaminations of the detectors. Rather than modelling these sources, we use a simple phenomenological parametrization that reproduces the spectrum shown in Ref.~\cite{SuperCDMS:2022kse} for the Si 1~cm${}^3$ detector of Upgrade~C,
\begin{equation} \label{eq:bkgER}
    \frac{dR_\text{ER}}{dE_R}=A_\text{ER}\left(\frac{E_R}{1~\text{eV}}\right)^{-1/4}+0.07~\text{events/(kg\,day\,keV)}\, ,
\end{equation}
with the power law held constant above 25~eV. The constant term approximates the smaller contributions from surface events, neutrons and $^{206}$Pb recoils shown in the same figure. For Si, that spectrum corresponds to $A_\text{ER}\simeq1.5$~events/(kg\,day\,keV). For Ge no spectrum is shown, and the text only states that the electron-recoil background is lower than in Si, so we leave $A_\text{ER}$ free.

To fix $A_\text{ER}$, we compute the median 90\% CL exclusion sensitivity of each 0V detector with the Asimov data set~\cite{Cowan:2010js}, never stronger than the background-free limit of 2.3 signal events, and compare it with the official one. Without background, our sensitivity far above threshold would be up to two orders of magnitude stronger than the official one, which shows that the official projections are background limited (less so for the 1~cm${}^3$ Si detectors, whose exposure is small). With the background model, the best agreement is obtained for $A_\text{ER}=4.5$ (Si) and $0.5$ (Ge)~events/(kg\,day\,keV), which we adopt. The value for Si is three times the one read from the spectrum, but the sensitivity changes only by a factor $\sim1.5$ between the two, a difference that may come from systematic uncertainties included in the official analysis. With these values, our sensitivities agree with the official ones within a factor of two, and typically within 30\%, for $m_\chi\gtrsim3\,m_\text{kin}$, in all nine configurations of Upgrades~A, B and C.

\bibliographystyle{JHEP}
\bibliography{biblio}

\end{document}